\documentclass[11pt,a4paper]{article}
\usepackage[a4paper,left=23mm,right=23mm,top=23mm,bottom=21mm]{geometry}
\usepackage[T1]{fontenc}
\usepackage[utf8]{inputenc}
\usepackage{amsmath,amssymb,mathptmx,graphicx,bm,microtype,caption,xcolor,etoolbox}
\usepackage[numbers,sort&compress]{natbib}
\usepackage[hidelinks]{hyperref}

\title{\bfseries A hidden stage of magnetic recovery revealed by the transition profile}
\author{Danilo Comini, Omar Abdul-Aziz, Paul H. M. van Loosdrecht$^{*}$, Hamoon Hedayat$^{*}$\\[4pt]
{\small\itshape II. Physikalisches Institut, Universit\"at zu K\"oln, Z\"ulpicher Stra\ss e 77, 50937 K\"oln, Germany}\\[2pt]
{\small $^{*}$Corresponding authors: pvl@ph2.uni-koeln.de, hedayat@ph2.uni-koeln.de}}
\date{}
\begin{document}
\maketitle
\begin{abstract}
Recovery of an ordered phase from photoexcitation requires restoring both the amplitude of the order and its spatial organization, yet optical experiments usually follow only the amplitude at a single temperature. Here we time-resolve the N\'eel transition of the van der Waals antiferromagnet FePSe$_3$ by sweeping the temperature at fixed pump-probe delays. The pump shifts the high-temperature edge of the photoinduced magneto-optical response to lower temperature and broadens it, with an overall increase in broadening for stronger excitation. On a nanosecond timescale the edge moves back and the order far below the transition largely recovers, but, contrary to the predictions of the thermal and critically slowed relaxation models considered here, the edge stays broad; it is sharp again by the next pulse, microseconds later. This persistent broadening is the signature expected of zigzag antiferromagnetic domains, whose walls suppress the order near the transition until the domains coarsen. The transition profile thus reveals a stage of magnetic recovery hidden from measurements at a single temperature.
\end{abstract}

Femtosecond light pulses can suppress magnetic order~\cite{beaurepaire1996,koopmans2010,carpene2015,kimel2005,kirilyuk2010}, melt charge-density waves~\cite{abdulaziz2026} and drive quantum materials to states that are inaccessible in thermal equilibrium~\cite{basov2017,delatorre2021}. How the ordered phase recovers afterwards is usually inferred from the amplitude of its order parameter, followed in time at a fixed temperature. However, a recovered amplitude does not imply a recovered ordered state. Magnetic order can continue to evolve long after the photoexcited carriers have recombined, as the delayed emergence of a metastable magnetic order in Ca$_2$RuO$_4$ has shown~\cite{li2025hidden}.

The recovery of a symmetry-broken phase involves two physically distinct processes: the restoration of the local amplitude of the order parameter and the re-establishment of correlations between spatially separated regions. Local relaxation can restore the amplitude without restoring the correlations that characterize the equilibrium ordered phase. Where the order is suppressed and then forms again, regions farther apart than the correlation length can settle into different degenerate states, leaving domains and topological defects~\cite{kibble1976,zurek1985}. Such random selection has been observed directly for the phase of a magnon condensate~\cite{koster2026}, and a single femtosecond laser pulse can nucleate magnetic hopfions in the chiral magnet FeGe~\cite{chen2026hopfion}. Textures of this kind relax through the motion and annihilation of their walls and defects, a collective process that can last far longer than the local recovery of the amplitude~\cite{bray1994}, as observed in charge-density waves~\cite{yusupov2010,mertelj2013,zong2019defects,cheng2024,trigo2021}. 

\begin{figure}[htbp]
\centering
\includegraphics[width=0.85\textwidth]{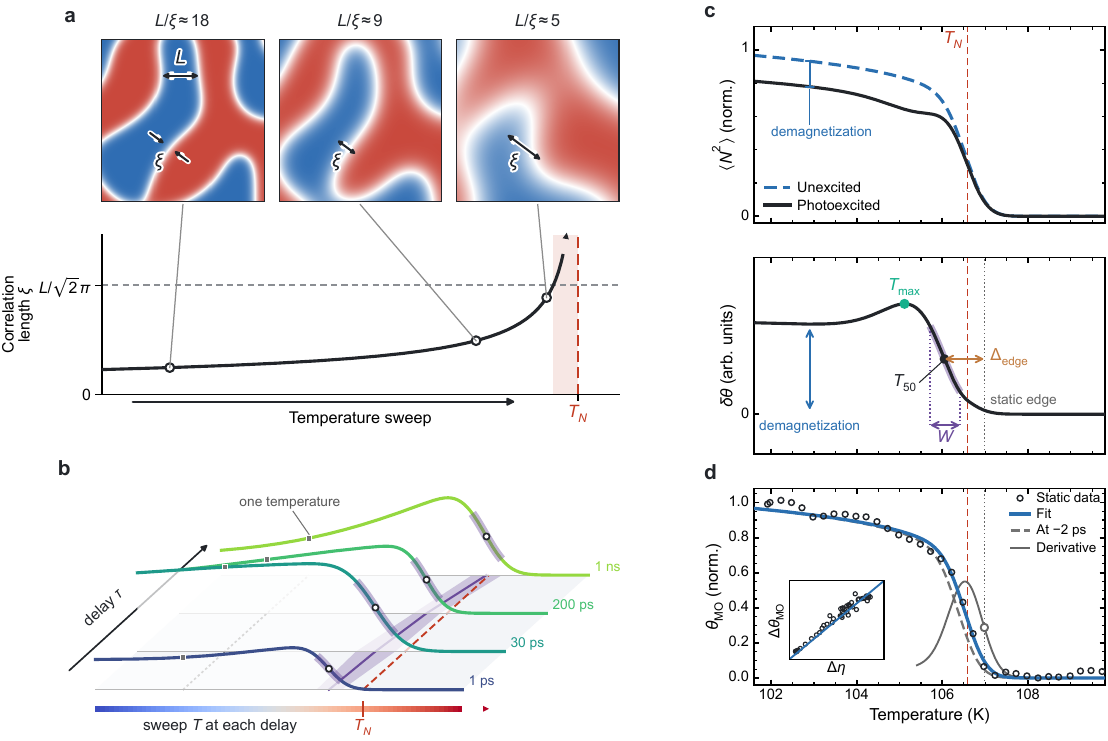}
\caption{\textbf{Temperature-resolved magnetic response.} (a) Schematic illustration of how finite domains of opposite N\'eel-vector sign would broaden a transition: as the transition is approached, an increasing fraction of the ordered regions is affected by domain walls. The domain size $L$, correlation length $\xi$ and dashed threshold are defined by the model in Methods. (b) At each pump-probe delay, a temperature sweep gives a transition profile $\delta\theta(T)$ (curves), with edge position $T_{50}$ (open circles) and width $W$ (thick segments). A fixed-temperature delay scan (grey squares) samples only one point on each profile. (c) Schematic equilibrium (dashed) and photoexcited (solid) signals $\langle N^{2}\rangle$ (top) and their difference $\delta\theta$ (bottom), indicating the demagnetization, $T_{\max}$, $T_{50}$, $W$ and $\Delta_{\rm edge}$. (d) Equilibrium transition and fit, with $T_N=106.5$~K. The high-temperature edge of its derivative (grey) defines the static reference (open circle). Dashed curve: the state before each pulse ($-2$~ps). Inset: photoinduced rotation versus ellipticity from 0.5~ps to 1~ns.}
\label{fig:exp}
\end{figure}

The shape of a phase transition encodes how the order is organized in space, information that its amplitude alone does not contain. In equilibrium, a finite system size cuts off the growth of correlations and thereby shifts and rounds the transition~\cite{fisher1972,barber1983}. Domains formed out of equilibrium are expected to act in the same way, with their size $L$ in place of the system size. The walls between them have a width set by the correlation length $\xi$, so that the order is reduced in a fraction of the sample of order $\xi/L$ (Fig.~\ref{fig:exp}(a)). Deep in the ordered phase, where $\xi\ll L$, this fraction is negligible and the amplitude appears recovered; near $T_N$, where $\xi$ grows towards $L$, the walls suppress a substantial fraction of the spatially averaged order and the transition is rounded. A magnet that still contains domains is therefore expected to look recovered when probed far below the transition while its transition is still rounded, and the transition sharpens only as the domains coarsen. This signature lies in the temperature dependence of the order and cannot be obtained from its evolution at a single temperature.

The growth of the correlation length near $T_N$ has a second, better-known consequence, critical slowing down~\cite{hohenberg1977}. In the zigzag antiferromagnet FePS$_3$, the demagnetization time grows markedly as the transition is approached~\cite{zhang2021}, and the zigzag order and an interlayer shear mode of the lattice recover with a common, critically slowed time~\cite{zhou2022}. Critical slowing down delays the recovery of the amplitude near $T_N$ whether or not domains are present, but the region that is still out of equilibrium contracts towards $T_N$ with time, so that the transition sharpens as it moves back towards its equilibrium temperature. A domain texture instead rounds the transition by an amount set by the domain size, which persists until the domains coarsen. The evolution of the edge width provides a means of distinguishing these scenarios.

The layered van der Waals antiferromagnet FePSe$_3$ offers what this comparison requires: an Ising-like order, a strong optical signature of that order and a narrow transition~\cite{burch2018,taylor1974,wiedenmann1981,chen2024npj,lemardele2024}. Below the N\'eel temperature, $T_N=106.5$~K, the out-of-plane Fe$^{2+}$ moments form ferromagnetic zigzag chains that are coupled antiferromagnetically~\cite{wiedenmann1981,lemardele2024}, and a strong easy-axis anisotropy makes the order Ising-like~\cite{chen2024npj,lemardele2024}, as in FePS$_3$~\cite{lancon2016}. The ordered state is thus one of a discrete set of symmetry-related states, and regions that order independently are separated by domain walls. The zigzag order produces a large magnetic linear dichroism that is even in the N\'eel vector~\cite{hwangbo2024,zhang2021observation,wagner2022dynamics}. For fixed zigzag-orientation populations, it measures the magnitude of the order irrespective of its sign, so that domains of opposite sign do not cancel, whereas the reduced order within the walls lowers the signal. Neutron scattering suggests that the transition is first order~\cite{chen2024npj}, and in unstrained flakes the dichroism sets in sharply at $T_N$~\cite{hwangbo2024}, so that a rounding of a fraction of a kelvin can be resolved.

Here we time-resolve the transition itself, by sweeping the temperature through $T_N$ at fixed pump-probe delays (Fig.~\ref{fig:exp}(b)). The displacement of the high-temperature edge of the photoinduced response and the demagnetization recover on a nanosecond timescale (Fig.~\ref{fig:two}(c,d)), whereas the edge stays broad throughout the first nanosecond (Fig.~\ref{fig:two}(e)) and has sharpened when the next pulse arrives, 6.67~$\mu$s later. States reached by different combinations of excitation fluence and time after excitation have different edge widths at nearly the same displacement. Neither the thermal nor the critically slowed relaxation models considered here account for this behaviour. It reveals a stage of the recovery that measurements at a single temperature do not detect, with the signature expected of a slowly coarsening domain texture.

\section*{Time-resolved transition profiles}

We detect the zigzag order through its magnetic linear dichroism, which rotates the polarization of the reflected probe by an angle $\theta_{\rm MO}$~\cite{boschini2015setup,carpene2013spincharge} (Methods and Supplementary Note~1). For fixed populations of the three zigzag orientations, $\theta_{\rm MO}\propto\langle N^{2}\rangle$, where $N$ is the N\'eel order parameter~\cite{saidl2017,tzschaschel2019,wagner2022static} (Supplementary Note~2). The rotation is therefore insensitive to the sign of $N$, whereas a redistribution of the orientations would change it~\cite{hwangbo2024}. We record the photoinduced rotation $\delta\theta(T,\tau)$ while the temperature $T$ is swept through $T_N$ at a fixed delay $\tau$. Each sweep gives the response across the transition at one instant of the recovery (Fig.~\ref{fig:exp}(b) and Supplementary Fig.~S10), of which a delay scan at a fixed temperature samples a single point.

Each profile has a simple structure (Fig.~\ref{fig:exp}(c)). Far below the transition the response varies slowly with temperature, and we call the fractional suppression of the squared order parameter there the demagnetization. Towards the transition the response rises to a maximum at $T_{\max}$ and then falls to zero on its high-temperature edge. We characterize this edge by its half-maximum point $T_{50}$ and its width $W=T_{20}-T_{80}$, taken from the crossings at 50\%, 80\% and 20\% of the maximum (Methods and Supplementary Note~3), and by its displacement $\Delta_{\rm edge}$ below the static edge, the high-temperature half-maximum of the derivative of the equilibrium transition (Fig.~\ref{fig:exp}(d)). The displacement measures the shift of the response in temperature, and the width the interval over which the suppression vanishes at the transition; their relation to the shift and rounding of the transition itself is discussed in Supplementary Note~4.

The repetition rate of the experiment gives access to a much later time. A sweep taken 2~ps before each pump pulse records the state 6.67~$\mu$s after the preceding one, an approach that has given access to intermediate timescales in Ca$_2$RuO$_4$~\cite{li2025hidden}. At that time the edge is $0.34\pm0.04$~K wide, consistent with the edge of the derivative of the equilibrium transition (Supplementary Note~5). By 6.67~$\mu$s the width has therefore recovered, and we take this negative-delay scan as its reference.

\section*{Persistent broadening during recovery}

\begin{figure}[htbp]
\centering
\includegraphics[width=0.85\textwidth]{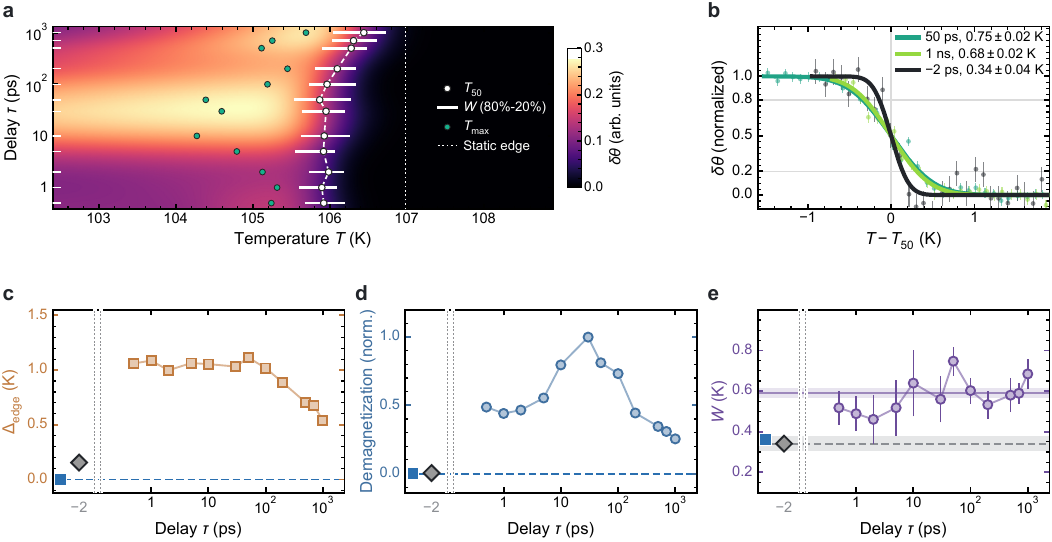}
\caption{\textbf{Persistent broadening during the recovery of the edge position.} (a) Evolution of the transition profiles, interpolated between the measured delays (ticks). Symbols show $T_{50}$ (circles), the edge width $W$ (bars, from $T_{80}$ to $T_{20}$) and $T_{\max}$ (green); the dotted line marks the static edge. (b) Measured edges at 50~ps, 1~ns and negative delay, normalized and aligned at $T_{50}$ (points), with error-function fits (lines); the legend gives the widths $W$. The edges at all delays are shown in Supplementary Fig.~S5. (c) to (e) Edge displacement (c), demagnetization (d) and edge width (e) versus delay. Grey diamonds indicate negative-delay values; blue squares indicate the static scan. In (e) the purple line and shading show the mean width at positive delays, and the grey line and shading show the negative-delay value. Error bars indicate the standard deviation.}
\label{fig:two}
\end{figure}

The pump displaces the edge to lower temperature by about 1.1~K within a picosecond (Fig.~\ref{fig:two}(a,c), Supplementary Fig.~S10 and Supplementary Note~6). The demagnetization develops more slowly and reaches its maximum, 16\%, near 30~ps (Fig.~\ref{fig:two}(d)). From 200~ps onwards both quantities relax exponentially, with time constants of $1.4\pm0.2$~ns for the demagnetization and $1.3\pm0.2$~ns for the displacement, measured from its negative-delay value. By 1~ns the displacement has fallen to about 0.5~K and the demagnetization to a quarter of its maximum.

The width of the edge behaves differently, and this is our central observation (Fig.~\ref{fig:two}(e)). At every positive delay the edge is broader than in the negative-delay scan, and it shows no systematic narrowing over the measured delays. Its mean over all positive delays is $0.59\pm0.02$~K, against the negative-delay reference of $0.34\pm0.04$~K, even as the edge moves back towards equilibrium by 0.6~K between 50~ps and 1~ns. The broadening is evident in the line shapes themselves: aligned at $T_{50}$, the edges at 50~ps and 1~ns are both about twice as broad as the negative-delay edge (Fig.~\ref{fig:two}(b)). The recovery of the edge position therefore does not entail a corresponding recovery of its shape, and the two resolve different aspects of the magnetic response.

Reconstructing the magneto-optical profile of the photoexcited state shows where the remaining suppression lies (Methods, Supplementary Figs.~S6 and S11(a) and Supplementary Note~7). At 1~ns the signal well below the transition has recovered to within 4\% of its equilibrium value, whereas just below $T_N$ it is still strongly suppressed. The demagnetization and the edge position thus relax on a nanosecond timescale, but the sharpness of the transition is restored only between 1~ns and 6.67~$\mu$s, in a stage of the recovery that the demagnetization does not reveal.

\section*{Tests of thermal and magnetic relaxation}

To establish whether a conventional relaxation process accounts for this behaviour, we compare the measured edges with heating and with critically slowed magnetic relaxation (Methods and Supplementary Notes~8 to 12). Both rest on one premise: if a single variable specifies the photoexcited state and the displacement grows monotonically with it, the width of the edge is a single-valued function of the displacement, however the state was reached. For heating, this variable is the temperature rise. A uniformly heated sample has the equilibrium profile shifted in temperature; its response, the difference of two shifted copies of one profile, has an edge that broadens with the shift (Supplementary Note~4), so that matching the measured displacement fixes the predicted width without a fit (Supplementary Fig.~S12(a)). Between 50~ps and 1~ns, the edge of a cooling sample would narrow by 1.1 to 1.3~K for each kelvin by which it moves back; the measured edge narrows by only $0.08\pm0.17$~K per kelvin, consistent with no change (Supplementary Figs.~S12(a) and S13). Up to 200~ps the measured edges are narrower than a heated edge at the same displacement, and at 1~ns the measured edge is 0.68~K wide, against 0.46~K for heating.

A uniform loss of amplitude added to the temperature rise does not remove the discrepancy: at a given displacement it hardly narrows the edge, and at 1~ns the measured width would require a uniform suppression of about 30\%, against the 4\% measured (Supplementary Note~10). The heating accumulated between pulses, assumed to be uniform and temperature-independent, is the same in every sweep of the delay series, so it can shift the series rigidly but does not change the width under this assumption and cannot produce a dependence on delay; the tested spatial distributions of the temperature rise do not reproduce the measured profiles either (Methods).

\begin{figure}[htbp]
\centering
\includegraphics[width=0.85\textwidth]{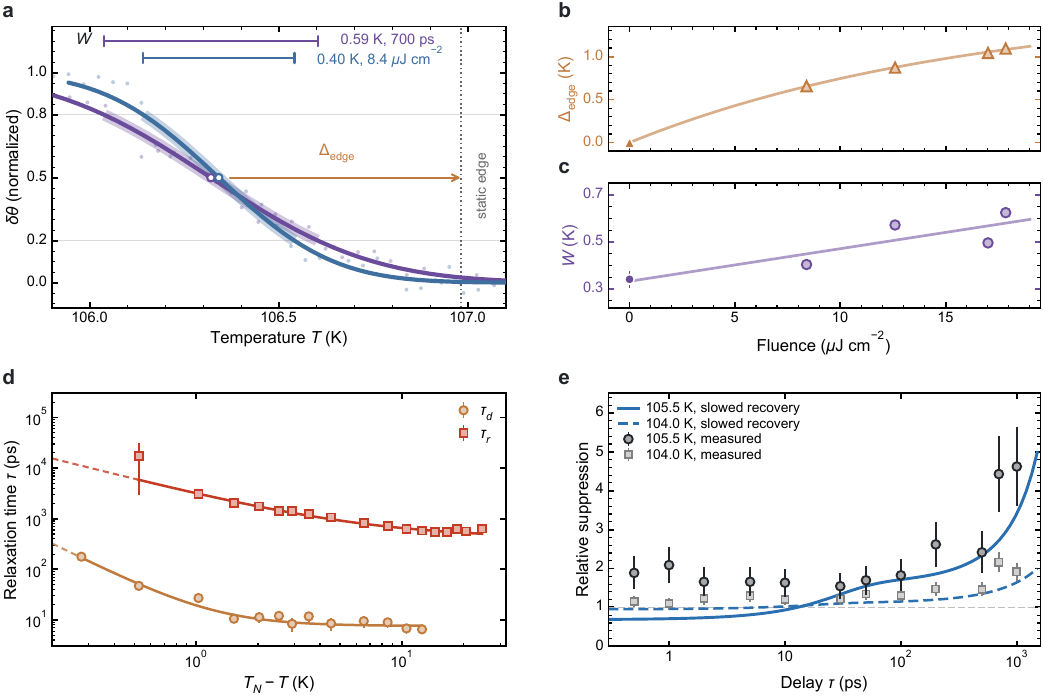}
\caption{\textbf{Different transition profiles at nearly equal displacement.} (a) Normalized edges of two states: 700~ps after excitation at 11.3~$\mu$J\,cm$^{-2}$ (purple) and 300~ps after 8.4~$\mu$J\,cm$^{-2}$ (blue). Points, data; lines, error-function fits, with their $T_{50}$ (open circles) and their interval between 80\% and 20\% (thick segments and bars at the top); the arrow marks $\Delta_{\rm edge}$ and the dotted line the static edge. (b,c) Displacement (b) and width (c) against fluence at 300~ps; the points at zero fluence are the unexcited state (b) and the negative-delay width (c); lines, a saturating form (b) and a guide to the eye (c). (d) Demagnetization time $\tau_d$ and recovery time $\tau_r$ from delay traces at fixed temperature, against $T_N-T$, with power-law fits (solid; dashed, continued towards $T_N$). (e) Relative suppression at 105.5~K (circles) and 104.0~K (squares), the fractional suppression $f$ divided by its mean deep in the ordered phase, with the slowed-recovery model built from the times in (d) (lines). A value of 1 indicates uniform suppression. Error bars indicate the standard deviation.}
\label{fig:memory}
\end{figure}

Critical slowing down~\cite{hohenberg1977,zhang2021,zong2019slowing} accounts for most of the suppression near $T_N$ at late delays but not for the width of the edge. The demagnetization and recovery times, measured in delay traces at fixed temperature, lengthen towards $T_N$ (Fig.~\ref{fig:memory}(d)). A slowed-recovery model built from these times (Methods) reproduces the recovery of the displacement and most of the concentration of the suppression just below $T_N$ at late delays (Fig.~\ref{fig:memory}(e) and Supplementary Fig.~S11), but its edge narrows to a third of its early width by 1~ns (Supplementary Fig.~S12(b)). In each of these descriptions an edge that moves back towards $T_N$ sharpens; the measured edge moves back and stays broad. The discrepancy is therefore not a quantitative mismatch of relaxation times: the descriptions impose a relation between the position and the width of the edge that the measurement does not follow. The suppression near $T_N$ thus does not separate slowing down from a domain texture; the width of the edge does (Supplementary Fig.~S8 and Note~15).

The premise can also be tested without any model, by reaching the same displacement through two independently controlled experimental parameters, the time elapsed after excitation and the excitation fluence. Both routes reach nearly the same displacement, 0.67~K at 700~ps after 11.3~$\mu$J\,cm$^{-2}$ and 0.66~K at 300~ps after 8.4~$\mu$J\,cm$^{-2}$, but not the same width, $0.59\pm0.03$ and $0.40\pm0.03$~K (Fig.~\ref{fig:memory}(a)): the strongly excited state keeps its broader edge after its displacement has relaxed to that of the weakly excited one. Over the fluence series at 300~ps, the displacement grows from 0.66 to 1.09~K and the width, although not monotonically, from 0.40 to 0.62~K between 8.4 and 17.8~$\mu$J\,cm$^{-2}$ (Fig.~\ref{fig:memory}(b,c) and Supplementary Fig.~S14(a)).

\section*{Domain textures and transition broadening}

A transition that stays rounded after the amplitude has largely recovered, whose width depends on how the state was reached, and that is sharp again 6.67~$\mu$s later, is the behaviour expected of a magnet that contains domains. The zigzag order of FePSe$_3$ has six symmetry-related states: three orientations of the chains, related by the threefold symmetry of the honeycomb lattice~\cite{hwangbo2024,yao2026}, each with two signs of the N\'eel vector, related by time reversal. Where the pump suppresses the order and it forms again, neighbouring regions can settle into different states. Whether the pump creates new walls in this way or displaces existing ones, the amplitude within each domain can recover while the arrangement of the domains is still far from equilibrium.

Within one zigzag orientation, the N\'eel order parameter is the product of a local amplitude and a sign,
\begin{equation}
N(\mathbf r,t)=m(\mathbf r,t)\,s(\mathbf r,t),\qquad s=\pm1,
\label{eq:ms}
\end{equation}
and a probe that measures $N^{2}$ does not distinguish domains of opposite sign. It does register the walls between them, in which the amplitude is reduced over a distance set by the correlation length $\xi$. In a minimal model of such walls (Methods), $\xi$ and with it the width of the walls grow towards $T_N$, and a pattern of domains of size $L$ removes a fraction of the order that scales as $\xi/L$. The same domains that hardly affect the signal well below $T_N$ thus suppress a large part of the order near the transition and round it, as a finite sample size or disorder does~\cite{fisher1972,barber1983,griffiths1969,harris1974,imry1980,vojta2003smearing} (Fig.~\ref{fig:exp}(a) and Supplementary Note~13). A denser network of walls after stronger excitation would likewise explain why the width grows with fluence.

\begin{figure}[htbp]
\centering
\includegraphics[width=0.85\textwidth]{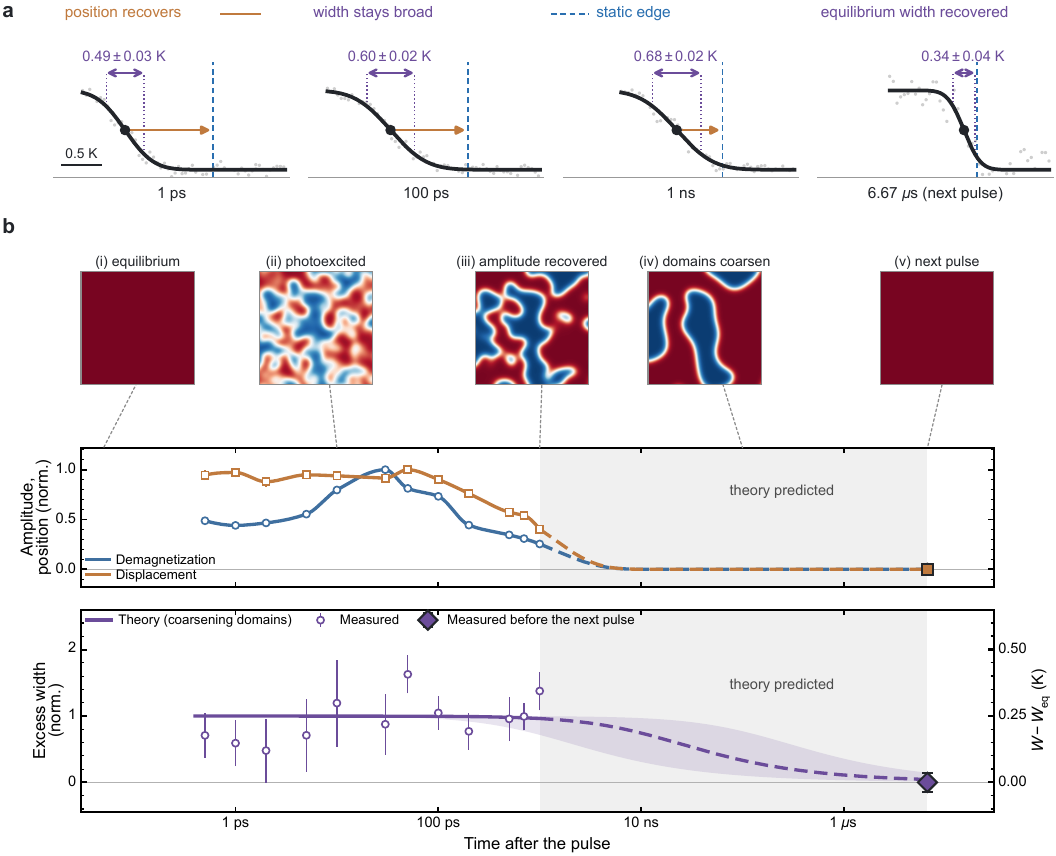}
\caption{\textbf{Persistent edge broadening and the domain-coarsening picture.} (a) Edges at three measured delays and before the next pulse (6.67~$\mu$s after the preceding pulse). Points, data; lines, error-function fits; symbols mark $T_{50}$ and the static edge, and the value above each edge is its width $W$; scale bar, 0.5~K. (b) Recovery of the demagnetization and of the edge displacement, measured from its negative-delay value, both normalized to their maxima (upper panel), and of the excess edge width (lower panel). Points, measurements; solid lines in the upper panel join the points; dashed lines there, the exponential recovery fitted from 200~ps; lines in the lower panel, the domain-coarsening model (Methods); purple shading, coarsening times $t^*$ from 1 to 150~ns. The grey region contains no measurements; the dashed curves there are model extrapolations. Above, simulated snapshots show the local amplitude recovering before oppositely signed domains coarsen; they are not images of the sample. Error bars indicate the standard deviation.}
\label{fig:concept}
\end{figure}

In this picture the recovery proceeds as follows (Fig.~\ref{fig:concept}). Within a picosecond the pump displaces the edge, and near 30~ps the demagnetization far below $T_N$ reaches its maximum (Fig.~\ref{fig:two}(d)). Over the following nanoseconds the amplitude relaxes locally, while the walls persist and keep the transition rounded. The wall density then decreases through curvature-driven motion and annihilation~\cite{allen1979,bray1994}, a collective process whose duration grows as the square of the domain size, $t^{*}\sim(L_0/\xi)^{2}\tau_m$, where $L_0$ is the initial domain size and the measured demagnetization time of approximately 7.6~ps far below $T_N$ is used as an estimate of the microscopic relaxation time $\tau_m$ (Methods and Supplementary Note~14). By 6.67~$\mu$s the transition has regained its equilibrium width. In this sequence, the eventual coarsening of the proposed domain texture occurs outside the directly resolved delay range, and the walls themselves are inferred from the transition profile, not imaged. If stronger excitation produces smaller initial domains without substantially modifying their mobility, the model predicts a shorter characteristic coarsening time despite the larger initial broadening.

The symmetry of the zigzag order provides further constraints on the microscopic origin of the persistent broadening. In FePSe$_3$, uniaxial strain acts as a conjugate field to the vestigial three-state Potts-nematic order, lifting the degeneracy of the zigzag orientations and inducing optical anisotropy above the magnetic ordering temperature~\cite{hwangbo2024}. The transient shows no systematic response above the transition (Supplementary Note~15), which argues against a homogeneous symmetry-breaking strain as the dominant mechanism. Similarly, a temperature-independent redistribution of the populations of the zigzag orientations would mainly rescale the magnitude of the magneto-optical response, rather than account for the selective suppression of order near the transition. Between 500~ps and 1~ns, the fractional suppression at 105.5~K exceeds that deep in the ordered phase by more than a factor of two (Fig.~\ref{fig:memory}(e)). Although phase coexistence at a first-order transition, spatially inhomogeneous magnetoelastic distortions~\cite{zhou2022} or a transient change of the homogeneous magnetic free energy cannot be excluded, domain walls between symmetry-related zigzag states offer a microscopic interpretation that follows directly from the degeneracy of the equilibrium magnetic order.

\section*{Discussion}

Our results separate the recovery of the magnetic order deep in the ordered phase from the recovery of the sharpness of the transition. By 1~ns the magneto-optical signal deep in the ordered phase has recovered to within 4\% of its equilibrium value, yet the high-temperature edge of the transient response remains about twice as broad as its equilibrium reference. Moreover, the transition profile depends on how a state was reached. Two states with nearly the same edge displacement have different edge widths: the more strongly excited state keeps a broader edge after its displacement has relaxed to that of the weakly excited one. Across the delay series, the width also does not follow the demagnetization, which falls from 16\% to 4\% while the edge stays broad. The photoinduced state therefore retains information about how it was reached that is encoded neither in the magnitude of the order deep in the ordered phase nor in the displacement of the edge.

A natural interpretation of this additional degree of freedom follows from the distinction, for a fixed zigzag orientation, between the local amplitude of the order parameter, $\langle N^{2}(\mathbf r)\rangle$, and its spatial correlations, $\langle N(\mathbf r)N(\mathbf r+\mathbf R)\rangle$. Whereas the former can approach its equilibrium value through local relaxation, the latter remains sensitive to the spatial arrangement of the symmetry-related states. In the dynamics of phase ordering~\cite{bray1994}, the recovery of the magnetic correlations is therefore governed not only by the local relaxation of the N\'eel order parameter but also by the collective evolution of the domain texture. The persistent broadening in FePSe$_3$ is consistent with such a separation of local and collective dynamics, and reveals a stage of magnetic recovery that is hidden from measurements at a single temperature. Although the present measurements do not resolve the domain texture directly, this stage and its dependence on how the state was reached are established independently of that interpretation.

The distinction between the recovery of the amplitude and the restoration of spatial coherence has been established in photoexcited charge-density waves, where the formation and subsequent annihilation of topological defects govern the recovery of long-range order~\cite{zong2019defects,cheng2024,trigo2021,yusupov2010,mertelj2013}. In correlated antiferromagnets, collective relaxation has also been associated with coupled magnetic and structural degrees of freedom~\cite{zhou2022} and with the delayed emergence of competing magnetic phases~\cite{li2025hidden}. Here, a separation of relaxation timescales emerges during the recovery of the equilibrium magnetic phase itself, without the need to invoke a competing order. The experimental challenge in this case is that the magneto-optical response, being even in the N\'eel order parameter, does not distinguish time-reversed magnetic domains. Our approach exploits the enhanced sensitivity of the order near the transition to spatial perturbations that remain nearly invisible deep in the ordered phase. The temperature dependence of a spatially averaged observable can thus retain signatures of collective ordering dynamics even when its magnitude has largely recovered. This establishes the time-dependent transition profile as a complementary spectroscopic observable of nonequilibrium phase ordering, with implications for charge-density-wave, ferroelectric and superconducting systems. More generally, our findings demonstrate that the recovery of a symmetry-broken phase is not fully characterized by the temporal evolution of its order-parameter amplitude, but requires consideration of how the order is re-established in space. The experimental question thus shifts from how rapidly the order parameter recovers to whether the recovering system has regained the properties of its equilibrium ordered state.

\section*{Acknowledgments}
This work was supported by the Deutsche Forschungsgemeinschaft (DFG) through CRC 1238 (Project No. 277146847, Subproject B05). H.H. conceived and designed the project. D.C. performed the experiments and analysed the data. H.H. and P.H.M.v.L. supervised the work. D.C., O.A.-A., P.H.M.v.L. and H.H. contributed to the discussions. H.H. wrote the manuscript with D.C., and all authors commented on the manuscript.

\section*{Data availability}
The raw data underlying the figures and the code are available from the corresponding authors and will be deposited in Zenodo on publication. The model results are numerical solutions of the equations given in the Methods and Supplementary Information.

\clearpage
\section*{Appendix: Methods}

\subsection*{Sample and measurements}
Single crystals of FePSe$_3$ (HQ Graphene) were cleaved and mounted in an optical cryostat. Pump pulses at 650~nm had a duration of approximately 150~fs and a repetition rate of 150~kHz (6.67~$\mu$s pulse separation). The probe was a weak white-light supercontinuum filtered to wavelengths above 715~nm. Both beams were linearly polarized and incident quasi-collinearly at approximately $33^{\circ}$, with pump and probe spot diameters of approximately 200 and 80~$\mu$m, respectively (Supplementary Fig.~S1). Rotation and ellipticity were measured by balanced polarimetry and lock-in detection~\cite{boschini2015setup,carpene2013spincharge}. Temperature sweeps were acquired at fixed pump-probe delay while warming at approximately 1~K\,min$^{-1}$. The delay series covered 0.5~ps to 1~ns at 11.3~$\mu$J\,cm$^{-2}$, with a $-2$~ps reference. The fluence series covered 8.4 to 17.8~$\mu$J\,cm$^{-2}$ at 300~ps.

\subsection*{Signal and reconstruction of the suppression}
Lock-in detection measures the difference between the pump-off and pump-on magnetic signals under periodic excitation,
\begin{equation}
\delta\theta(T,\tau)\propto S_{\rm u}(T)-S_{\rm d}(T,\tau)=S_{\rm u}(T)\,f(T,\tau),
\label{eq:def}
\end{equation}
where $S_{\rm u}$ and $S_{\rm d}$ denote the magneto-optical profiles of the pump-off (unexcited) and pump-on (photoexcited) states, the proportionality constant is $1/\kappa$, with $\kappa$ determined as described below, and $f$ is their fractional difference. For fixed zigzag-orientation populations, the magnetic signal follows $\theta_{\rm MO}\simeq C(T,\omega)N^{2}$, with a temperature- and frequency-dependent coefficient $C$~\cite{saidl2017,tzschaschel2019,wagner2022static,zhang2021observation}. More generally, the linear dichroism depends on the imbalance of the three zigzag orientations~\cite{hwangbo2024} (Supplementary Fig.~S3 and Note~2). The negative-delay scan is approximately the difference of two equilibrium profiles separated by a small temperature difference between the pump-on and pump-off half-cycles, so its integral over temperature is proportional to $S_{\rm u}$; normalizing $S_{\rm u}$ to one at 100.5~K fixes $\kappa$. The photoexcited profile is then $S_{\rm d}=S_{\rm u}-\kappa\,\delta\theta$ and the fractional suppression $f=\kappa\,\delta\theta/S_{\rm u}$ (Supplementary Note~7 and Supplementary Figs.~S6 and S11(a)). Relative suppression is defined as $f$ divided, at each delay, by its mean between 100.8 and 102.3~K; the demagnetization is averaged 7.5 to 11~K below $T_N$.

\subsection*{Equilibrium transition}
The static magneto-optical profile (Fig.~\ref{fig:exp}(d)) has a rounded transition, which could reflect a distribution of local ordering temperatures due to disorder~\cite{trepka2022,imry1979} or residual strain affecting zigzag-orientation populations~\cite{hwangbo2024,yao2026}. We parameterize it by a power law $(1-T/T_c)^{2\beta_{\rm st}}$ averaged over a distribution of local transition temperatures $T_c$ centred at $T_N$. The fit yields $T_N=106.5$~K. The high-temperature half-maximum of the derivative of the static profile defines zero displacement.

\subsection*{Position and width of the edge}
After subtracting the baseline above the transition, we smooth each sweep and normalize it to its maximum. On the falling edge, $T_{80}$, $T_{50}$ and $T_{20}$ denote the 80\%, 50\% and 20\% crossings. We define the edge position as $T_{50}$ and its width as $W=T_{20}-T_{80}$ (Supplementary Note~3). Error-function fits to the edges (Figs.~\ref{fig:two}(b), \ref{fig:memory}(a) and \ref{fig:concept}(a)) give consistent widths (Supplementary Table~S1). Uncertainties are one standard deviation.

\subsection*{Tests of a single variable}
If the photoinduced response is uniquely specified by an internal variable $\lambda(\tau,F)$, where $F$ is fluence, both $W$ and $\Delta_{\rm edge}$ depend on $\lambda$. Over an interval in which displacement is an invertible function of $\lambda$, eliminating this variable gives
\begin{equation}
W=g(\Delta_{\rm edge}).
\label{eq:single}
\end{equation}
For uniform heating, $\lambda=\delta T$, the temperature rise. The predicted transient is
\begin{equation}
\delta\theta_{\rm heat}(T;\delta T)\propto S_{\rm eq}(T)-S_{\rm eq}(T+\delta T),
\label{eq:heat}
\end{equation}
where $S_{\rm eq}$ is the equilibrium profile. We calculate the thermal trajectory by shifting the reconstructed unexcited profile $S_{\rm u}$ and analysing the resulting differences like the data (Supplementary Fig.~S12(a) and Supplementary Note~10). At early delays the measured edges are 0.4 to 0.6~K narrower than this prediction, whereas the tested depth and lateral distributions of the temperature rise reduce the width by less than 0.1~K. Adding a uniform fractional suppression $a$ gives $S_{\rm eq}(T)-(1-a)S_{\rm eq}(T+\delta T)$, with the temperature rise set by the measured displacement and $a$ by the signal deep in the ordered phase. The slowed-recovery model uses rates from independent delay scans, and its nonlinear version two parameters fitted to the displacement. In each description the width is therefore predicted, with no parameter adjusted to it.

\subsection*{Relaxation times and response functions}
Demagnetization and recovery times, $\tau_d$ and $\tau_r$, are extracted from fixed-temperature traces (Fig.~\ref{fig:memory}(d) and Supplementary Note~11). Far below $T_N$, $\tau_d\approx7.6$~ps; we use this value as an estimate of the microscopic time $\tau_m$ in the domain model. In the slowed-recovery model, which is linear in the excitation, the response function $\Omega=(1-e^{-\tau/\tau_d})e^{-\tau/\tau_r}$ uses the measured temperature-dependent rates; its recovery factor alone, applied to the static profile, gives a width at 1~ns of approximately one-third of its early value (Supplementary Fig.~S12(b)). In the nonlinear model, $T_L=T+\delta T_0e^{-\tau/\tau_c}$ drives the local order towards equilibrium at a temperature-dependent rate; $\delta T_0$ and $\tau_c$ are fitted to the measured positions, and the edge again narrows as it moves back towards $T_N$ (Supplementary Note~12). Separately, a phenomenological two-component line shape describes the measured profiles within their noise (Supplementary Note~11 and Supplementary Fig.~S15(a)); the map in Fig.~\ref{fig:two}(a) interpolates these fits between the measured delays.

\subsection*{Illustrative domain-wall model}
For one zigzag orientation, we model the two time-reversed states $N=\pm m$ using a scalar Landau free energy and non-conserved relaxational dynamics~\cite{hohenberg1977,chaikin1995}:
\begin{equation}
\begin{aligned} F[N]&=\int d^dr\Bigl[\tfrac{\alpha}{2}(T-T_N)N^{2}+\tfrac{b}{4}N^{4}\\ &\qquad+\tfrac{\gamma}{2}|\nabla N|^{2}\Bigr],\\ \partial_tN&=-\Gamma_0\frac{\delta F}{\delta N}.\end{aligned}
\label{eq:mA}
\end{equation}
This model illustrates local amplitude relaxation and $180^{\circ}$ domain walls; it is not a critical theory of the reported first-order transition~\cite{chen2024npj}. Below $T_N$, the uniform amplitude relaxes on a timescale $\tau_m=[2\Gamma_0\alpha(T_N-T)]^{-1}$ and the wall profile is $N=m_{\rm eq}\tanh(x/2\xi)$, with $\xi=[\gamma/2\alpha(T_N-T)]^{1/2}$. Within this model, a domain of width $L$ supports a nonzero order parameter for $L>\sqrt2\,\pi\xi$. Curvature-driven wall motion gives $L^2=L_0^2+2c_m\xi^2t/\tau_m$, with $c_m$ of order unity~\cite{allen1979,bray1994}, and a characteristic coarsening time $t^*=(L_0/\xi)^2\tau_m/(2c_m)$. This assumes a common relaxation coefficient for the amplitude and the walls. If the domain size limits correlations and continuous-transition finite-size scaling with $\nu=1$ applies, the excess response width is modelled as
\begin{equation}
\Delta W(t)=\Delta W_0\bigl(1+t/t^{*}\bigr)^{-1/2}
\label{eq:mfss}
\end{equation}
(Supplementary Note~13). Under these assumptions, the absence of resolved narrowing up to 1~ns and the narrow negative-delay reference give $t^*>1.0$~ns and $t^*\lesssim150$~ns, corresponding to $L_0/\xi\approx16$ to 200 for $c_m=1$ (Supplementary Note~14). These are conditional model estimates, not independent measurements. The maps in Fig.~\ref{fig:exp}(a) and the snapshots in Fig.~\ref{fig:concept}(b) are illustrative solutions of equation~\eqref{eq:mA}.

\end{document}